\documentclass[11pt,a4paper]{article}
\usepackage[T1]{fontenc}
\usepackage{lmodern}
\usepackage[margin=25mm,headheight=14pt]{geometry}
\usepackage{amsmath,amssymb,amsthm,booktabs,microtype,xcolor,fancyhdr}
\usepackage[numbers,sort&compress]{natbib}
\usepackage{hyperref}
\definecolor{ink}{HTML}{15394B}
\definecolor{accent}{HTML}{14645E}
\hypersetup{colorlinks=true,linkcolor=ink,citecolor=accent,urlcolor=accent,
pdftitle={Distinct thresholds for exterior wells and synchronized scalar clouds on Kerr},
pdfauthor={Wen-Xiang Chen}}
\newtheorem{theorem}{Theorem}

\newtheorem{corollary}[theorem]{Corollary}
\theoremstyle{remark}

\newcommand{\doi}[1]{\href{https://doi.org/#1}{\nolinkurl{#1}}}
\numberwithin{equation}{section}
\allowdisplaybreaks[1]
\begin{document}
\thispagestyle{plain}
\begin{center}
{\LARGE\bfseries\color{ink} Distinct thresholds for exterior wells and\\[4pt]
synchronized scalar clouds on Kerr\par}
\vspace{12pt}
{\large Wen-Xiang Chen}\\[4pt]
{\small School of Electronic Information Engineering,\\
Guangzhou City University of Technology\\
\href{mailto:chenwx@gcu.edu.cn}{\texttt{chenwx@gcu.edu.cn}}}
\end{center}
\begin{abstract}
For a massive scalar on Kerr, how far does a radial well take us toward a bound state? We fix
the angular indices $\ell\ge m\ge1$ and the ratio $Y=\mu^2/\omega^2\ge2$, and allow the spin
and mass scale to vary. A single angular eigenvalue at extremal synchronization defines
$b=2K_{\ell m}(m^2(Y-1)/4)+m^2(Y-4)$ in the convention specified below. A well below the trial
energy occurs for some strictly superradiant parameters exactly when $b<0$. A synchronized,
horizon-regular, decaying cloud exists for some subextremal spin exactly when $b<-1/2$. The
shift comes from the radial kinetic energy through the sharp Hardy constant $1/4$. In the
interval $-1/2\le b<0$ an allowed pocket can form even though the cloud boundary conditions
cannot be met anywhere in the synchronized family. Below the cloud threshold the number of
crossing spins up to $\lambda=r_-/r_+$ grows as
$\pi^{-1}\sqrt{-1/4-b/2}\,|\log(1-\lambda)|+O(1)$. We derive the well criterion by counting
roots on the exterior half-line, and the cloud criterion by comparing radial quadratic forms.
Rational angular bounds resolve the two thresholds at finite $m$. Direct integration estimates
one cloud spin for $\ell=m=20$ and $Y=2.1$. Analytical continuation from such clouds gives
growing modes at nearby masses. All existence statements concern the linear test field.
\end{abstract}

\section{The question behind the potential well}\label{sec:intro}

The mass of a scalar field can confine radiation that extracts rotational energy from a Kerr
black hole~\cite{r3,r4,r5,r6,r7}. This process motivates searches for ultralight fields using
black-hole spins~\cite{r8,r9}, within a wider range of dark-matter models~\cite{r10,r11}. A
common first step is to inspect the separated radial potential. Its derivative is a rational
function whose numerator has degree at most four. A root count is much cheaper than a spectral
calculation. What does that count actually tell us about a physical mode?

There are three distinct tests. A local minimum is a statement about the slope of a chosen
potential. An allowed pocket requires that the potential fall below the specified energy beyond
a barrier. A real bound mode must be regular at the future horizon and decay at infinity. Flux
conservation fixes its frequency to $m\Omega_H$. Even then the two endpoint solutions must
match. The distinction matters near extremality, where a pocket can extend through a long
radial interval and the cost in gradient energy becomes decisive.

We compare the tests at fixed $Y=\mu^2/\omega^2$ and angular mode, allowing the dimensionless
frequency and spin to vary. At synchronization, $\mu=\sqrt Y\,m\Omega_H$ changes with spin for
fixed black-hole mass. These quantifiers make it possible to compare two onsets using the same
angular number $b_{\ell m}(Y)$ in Eq.~\eqref{eq:b-def}. For $Y\ge2$ the outcome is
\begin{center}
\begin{tabular}{@{}lcc@{}}
\toprule
Angular value & Allowed pocket for some trial & Cloud for some spin\\
\midrule
$b\ge0$ & No & No\\
$-1/2\le b<0$ & Yes & No\\
$b<-1/2$ & Yes & Yes\\
\bottomrule
\end{tabular}
\end{center}
The middle row gives a concrete way to distinguish the potential test from the spectral test.
For example, $\ell=m=5$ and $Y=2.1$ fall in this row, as certified by
Table~\ref{tab:thresholds}. At the same $Y$ the mode $\ell=m=20$ falls in the last row. A
matched solution for that mode is computed in Sec.~\ref{sec:shooting}. A pocket and a cloud in
the last row need not occur at the same parameter point.

\subsection{Relation to potential and cloud bounds}

For the radial variable $r$ and wavefunction $\sqrt{\Delta}R$, Hod
\cite[Eqs.~(17)--(19)]{r14} used the sign of the large-radius slope
to propose $\omega^2>\mu^2/2$ as a necessary condition for a well.
The same premise entered the cloud estimate in
Ref.~\cite[Eqs.~(19)--(22)]{hodnear}. A decreasing tail allows a
minimum at finite radius followed by another maximum. Counting all
exterior extrema tests exactly this possibility. Myung~\cite{r17}
also questioned the inference from the potential in $r$ and examined
a potential in a tortoise coordinate. We retain the original potential
for the count and return to the radial boundary conditions for the
spectral question.

With $\lambda=r_-/r_+$, Huang et al.~\cite{r15} obtained a sufficient
condition for a single exterior maximum at
$\mu<\sqrt{2}m\Omega_H$, $\omega<\mu/\sqrt{2}$ and
$\lambda<\lambda_*$, where $\lambda_*\simeq0.802$ is the positive root of
$1+\lambda-2\lambda^2-\lambda^3=0$. Chen and Huang~\cite{chenhuang} treated another
restricted frequency interval. Lin et al.~\cite{r16} found the
sufficient criterion $\omega<\mu/\sqrt{3}$ for the extremal Kerr
potential in the superradiant sector. The spin-dependent estimate
$2\omega^2\le(1-\lambda^2)\mu^2$ appeared in
Ref.~\cite[Eq.~(41)]{chencomment}. An earlier version of the present
work~\cite{early} studied that estimate under
$\mu<\sqrt{2}m\Omega_H$. The revised analysis below treats the
exterior extrema and the synchronized spectrum at fixed angular mode
and ratio $Y=\mu^2/\omega^2$.

The synchronized boundary problem already has a spin-dependent
necessary mass bound~\cite[Eqs.~(31)--(32)]{hodbound}. Writing
$s=\sqrt{1-\lambda^2}$ and rationalizing $1-s=\lambda^2/(1+s)$
gives
\begin{equation}\label{eq:hod-bound}
  Y < \frac{2(1+\lambda)(1-s)-\lambda^2}{\lambda^3}
     =\frac{2}{1+s}+\frac{\lambda}{(1+s)^2}<3.
\end{equation}
Thus the uniform cloud bound $Y<3$ follows already from that work.
Hod's large-$m$ WKB spectrum~\cite[Eqs.~(3.14)--(3.15)]{hodwkb}
approaches the spin-dependent bound at fixed spin, fixed $\ell-m$
and fixed radial overtone. Its leading value of $Y$ exceeds $2$ at
sufficiently high spin and tends to $3$ as $\lambda\to1$.
The exact extremal horizon powers were computed in
Ref.~\cite{r19}, and near-extremal resonance matching in Ref.~\cite[Eq.~(49)]{hodnear} already
involved a logarithmic phase in the horizon separation. Here we bound the error in a count of
spin crossings at fixed, finite angular indices. Shlapentokh-Rothman~\cite{shlap} proved the
existence of real synchronized modes and nearby growing modes for
suitable masses at each fixed rotating subextremal geometry. Our
existence question fixes $(\ell,m,Y)$ and varies the spin, tuning the
mass to synchronization. This change of parameters permits an exact
comparison of the well and cloud thresholds at finite $m$.

\section{From the wave equation to a real radial potential}\label{sec:setup}

\subsection{Separation and the angular estimate}

Take a fixed Kerr metric with $M>0$ and $0<a<M$. We use signature
$(-+++)$ and units $G=c_{\rm light}=\hbar=1$. In Boyer--Lindquist
coordinates the line element can be written as a sum of squares~\cite{r1},
\begin{equation}
 ds^2=-\frac{\Delta}{\Sigma}(dt-a\sin^2\theta\,d\varphi)^2
 +\frac{\sin^2\theta}{\Sigma}\bigl[(r^2+a^2)d\varphi-a\,dt\bigr]^2
 +\Sigma\left(\frac{dr^2}{\Delta}+d\theta^2\right),
\end{equation}
where $\Sigma=r^2+a^2\cos^2\theta$ and
$\Delta=r^2-2Mr+a^2=(r-r_+)(r-r_-)$. Thus
$r_\pm=M\pm\sqrt{M^2-a^2}$, $r_++r_-=2M$, $r_+r_-=a^2$
and $\delta=r_+-r_->0$. At $r=r_+$ the null generator
$\partial_t+\Omega_H\partial_\varphi$ annihilates the second square,
giving $\Omega_H=a/(r_+^2+a^2)=a/(2Mr_+)$.

Consider a minimally coupled test scalar of mass $\mu>0$.
The quadratic action of a complex field is
$-\tfrac12\int (g^{ab}\partial_a\Phi^*\partial_b\Phi+
\mu^2|\Phi|^2)\sqrt{-g}\,d^4x$. A compactly supported variation in
$\Phi^*$, followed by integration by parts, gives
$\partial_a(\sqrt{-g}\,g^{ab}\partial_b\Phi)=\sqrt{-g}\,\mu^2\Phi$.
We omit self-interactions and backreaction. To see the separation
explicitly, set $\Phi=e^{-i\omega t+im\varphi}S(\theta)R(r)$ with real
$0<\omega<\mu$ and integers $\ell\ge m\ge 1$. The determinant of the
$t,\varphi$ block is $-\Delta\sin^2\theta$, so
$\sqrt{-g}=\Sigma\sin\theta$. Inverting that block gives
\begin{align*}
 \Sigma g^{tt}&=a^2\sin^2\theta-(r^2+a^2)^2/\Delta,\\
 \Sigma g^{t\varphi}&=a-a(r^2+a^2)/\Delta,\qquad
 \Sigma g^{\varphi\varphi}=1/\sin^2\theta-a^2/\Delta .
\end{align*}
Write $H(r)=(r^2+a^2)\omega-am$ and $c^2=a^2(\mu^2-\omega^2)$.
The terms containing $\omega$ and $m$ combine to
$H^2/\Delta-(a\omega\sin\theta-m/\sin\theta)^2$ after multiplication
by $\Sigma$. The remaining derivatives follow from $\Sigma g^{rr}=\Delta$
and $\Sigma g^{\theta\theta}=1$. Dividing out the mode on intervals
where $SR\ne0$, the wave equation becomes
\begin{align*}
 0={}&\frac{(\Delta R')'}{R}+\frac{H^2}{\Delta}+2am\omega-\mu^2(r^2+a^2)
 +\frac{(\sin\theta\, S_\theta)_\theta}{S\sin\theta}
 +c^2\sin^2\theta-\frac{m^2}{\sin^2\theta}.
\end{align*}
The radial expression must be a constant $K$, with angular expression
$-K$. The resulting linear equations extend through zeros of $R$ and $S$.
With $K=K_{\ell m}(c^2)$ the regular angular eigenvalue, they read
\begin{align}
 \mathcal L(c^2)S
 &:= -\frac{1}{\sin\theta}(\sin\theta\, S_\theta)_\theta
 +\left(\frac{m^2}{\sin^2\theta}-c^2\sin^2\theta\right)S=KS,
 \label{eq:angular}\\
 \Delta(\Delta R')'&+U R=0,\label{eq:radial}\\
 U&=H^2+\Delta[2am\omega-\mu^2(r^2+a^2)-K].\label{eq:U}
\end{align}
The comparison with the scalar spheroidal convention having angular
potential $+c^2\cos^2\theta$ requires a constant shift. Its eigenvalue
is $K+c^2$ because $-c^2\sin^2\theta=c^2\cos^2\theta-c^2$.
Our eigenvalue argument is the \emph{squared} spheroidal parameter.
The separation is related to the Kerr perturbation formalism of Ref.~\cite{r2}. The massive
scalar equations and spheroidal harmonics are discussed
in Refs.~\cite{r7,r18}.

At fixed $m$, use the scalar product with measure $\sin\theta\,d\theta$
and regularity at both poles. The eigenvalue indexed by $\ell$ has
position $\ell-m+1$ in increasing order. At $c^2=0$ the eigenfunctions
are the associated Legendre functions and $K_{\ell m}(0)=\ell(\ell+1)$.
For $0\le t_1\le t_2$, the change in the Rayleigh quotient of a
normalized trial function $f$ is
$-(t_2-t_1)\int_0^\pi\sin^2\theta\,|f|^2\sin\theta\,d\theta$.
It lies between $-(t_2-t_1)$ and zero. Taking the maximum on each
$(\ell-m+1)$-dimensional trial subspace and then the infimum over all
such subspaces preserves both inequalities. The min--max principle
therefore gives
\begin{align}
 -(t_2-t_1)&\le K_{\ell m}(t_2)-K_{\ell m}(t_1)\le 0,\label{eq:angular-lipschitz}\\
 \ell(\ell+1)-c^2&\le K_{\ell m}(c^2)\le\ell(\ell+1).\label{eq:angular-bound}
\end{align}
In particular, parameter limits of a fixed angular branch can be taken
without a small-$c^2$ expansion.

\subsection{Normal form and the two endpoints}

We retain the radial coordinate $r$ and set $\psi=\sqrt{\Delta}\,R$ on
$r>r_+$. Then $\Delta R'=\sqrt{\Delta}\,\psi'-\Delta'\psi/(2\sqrt{\Delta})$,
so differentiation cancels the two terms in $\psi'$.
Multiplying Eq.~\eqref{eq:radial} by $\sqrt{\Delta}$ now gives
\[
 \Delta^2\psi''+
 \left[U-\tfrac12\Delta\Delta''+\tfrac14(\Delta')^2\right]\psi=0 .
\]
The derivative terms sum to $-\Delta+(r-M)^2=M^2-a^2=\delta^2/4$.
Our potential is defined by
\begin{equation}
 \psi''+(\omega^2-V_1)\psi=0,\qquad
 V_1(r)=\omega^2-\frac{U(r)+\delta^2/4}{\Delta^2}.
 \label{eq:potential}
\end{equation}
All radial derivatives of $V_1$ are taken at fixed $M,a,\mu,\omega,\ell,m$.
This fixes $K$ throughout the radial differentiation.

Set $y=r-r_+$ and $H_+=H(r_+)=(r_+^2+a^2)(\omega-m\Omega_H)$.
Since $\Delta=y(y+\delta)$ and $U=H_+^2+O(y)$, the singular part
depends on $\sigma=H_+/\delta$ through
\begin{equation}
 V_1=-\frac{\sigma^2+1/4}{y^2}+O(y^{-1}),\qquad
 V_1'=\frac{2(\sigma^2+1/4)}{y^3}+O(y^{-2}).
 \label{eq:horizon}
\end{equation}
The term $1/4$ comes from the change of dependent variable. It
survives at synchronization and keeps $V_1'$ positive sufficiently
near the horizon for every fixed subextremal background. This expansion
requires $y/\delta\to0$.

At infinity, the three highest terms in $U$ are
$(\omega^2-\mu^2)r^4+2M\mu^2 r^3+
[2a^2(\omega^2-\mu^2)-K]r^2$. Multiply by
$\Delta^{-2}=r^{-4}[1+4M/r+(12M^2-2a^2)/r^2+O(r^{-3})]$.
Defining $b_\infty=2M(2\omega^2-\mu^2)$ and
$k_\infty=K+4M^2(\mu^2-3\omega^2)$ gives
\begin{equation}
 V_1=\mu^2-\frac{b_\infty}{r}+\frac{k_\infty}{r^2}+O(r^{-3}),
 \qquad
 V_1'=\frac{b_\infty}{r^2}-\frac{2k_\infty}{r^3}+O(r^{-4}).
 \label{eq:infinity}
\end{equation}
When $2\omega^2<\mu^2$ the signs of $V_1'$ at the two ends guarantee at
least one exterior maximum. At equality the leading term in $V_1'$ vanishes.
The next term matters unless it too vanishes.

\subsection{What a real trial frequency represents}\label{sec:flux}

Ingoing and decaying solutions can each be selected locally at real
frequency. A global solution must pass a flux test. At the horizon,
substitution of $\psi\sim y^\rho$ yields
$\rho(\rho-1)+\sigma^2+1/4=0$, so $R$ has exponents $\pm i\sigma$.
In advanced Kerr coordinates
$v=t+\int(r^2+a^2)\,dr/\Delta$ and
$\widetilde\varphi=\varphi+\int a\,dr/\Delta$, the Fourier factor acquires
the phase $\exp(i\int H\,dr/\Delta)$.
The regular ingoing solution cancels this phase, giving
$R=T_{\rm in}(y/r_+)^{-i\sigma}[1+O(y)]$ with
amplitude $T_{\rm in}$. At $\sigma=0$ the roots coincide and the regular
branch excludes the logarithmic solution.

At infinity put $k=\sqrt{\mu^2-\omega^2}>0$.
For $\psi\sim e^{-kr}(r/r_+)^\nu$ one has
$\psi''/\psi=k^2-2k\nu/r+O(r^{-2})$ at leading orders.
Matching Eq.~\eqref{eq:infinity} sets $\nu=b_\infty/(2k)$.
Division by $\sqrt\Delta\sim r$ gives the decaying branch
\begin{equation}
 R_{\rm dec}\sim T_\infty\,r^{-1}(r/r_+)^{M(2\omega^2-\mu^2)/k}e^{-kr}.
 \label{eq:tail}
\end{equation}
The inverse-radius term in $V_1$ thus changes the power multiplying
the exponential. To justify the asymptotic basis, set
$f=e^{-kr}(r/r_+)^\nu$, $\eta=V_1-\omega^2-f''/f=O(r^{-2})$ and
$\psi=fZ$. Then $(f^2Z')'=\eta f^2 Z$. With $Z\to1$ at infinity
the decaying branch is obtained by solving
\[
 Z(r)=1+\int_r^\infty\!dt\int_t^\infty\!ds\,
             \frac{f(s)^2}{f(t)^2}\eta(s)Z(s).
\]
For $s\ge t$ sufficiently large the ratio is at most
$e^{-k(s-t)}$ since $(\log f)'=-k+\nu/r\le-k/2$. If
$|\eta(s)|\le C/s^2$, the double integral acting on a bounded $Z$ is
at most $C\|Z\|_\infty/(kr)$ in modulus. The integral equation is
therefore a contraction on bounded continuous functions sufficiently
far out, with $Z=1+O(r^{-1})$ and $Z'=O(r^{-2})$ by differentiation.
Reduction of order gives the independent solution
$\psi_{\rm dec}(r)\int^r\psi_{\rm dec}(t)^{-2}\,dt$,
asymptotic to $(2kf)^{-1}$ for $\psi_{\rm dec}=fZ$ by
l'H\^opital's rule. This branch grows exponentially.

For real parameters subtract the conjugate of
$R^*(\Delta R')'+(U/\Delta)|R|^2=0$ from the equation itself.
The current $J=\Delta(R^*R'-R R'^*)/(2i)$ is constant.
On the decaying branch $J_\infty=0$. On the ingoing branch
$\Delta R'\sim-i H_+ R$ for $\sigma\ne0$, while $\Delta R'\to0$
on the regular synchronized branch. Hence
\begin{equation}
 J_H=-H_+|T_{\rm in}|^2,\qquad J_\infty=J_H=0
 \quad\Longrightarrow\quad \omega=m\Omega_H
 \label{eq:flux}
\end{equation}
for a nonzero ingoing solution that decays. The implication uses the
nonzero amplitude of the one-dimensional regular ingoing branch.
Synchronization is necessary for a real cloud. Decay must still be
imposed on that solution. In the strict superradiant range $0<\omega<m\Omega_H$,
the horizon current points outward in the radial sign convention for $J$.
The parameters of $V_1$ in this range specify trial frequencies.
A root count samples the radial equation without quantizing its
frequency. Growing quasibound modes require solving the boundary
value problem with complex $\omega$~\cite{r7}.

\subsection{A polynomial on the exterior half-line}\label{sec:polynomial}

Measure lengths in units of $r_+$ and put
\begin{equation}
 x=(r-r_+)/r_+,\quad \lambda=r_-/r_+,\quad d=1-\lambda,\quad
 u=\mu r_+,\quad w=\omega r_+ .
 \label{eq:dimensionless}
\end{equation}
The full exterior corresponds to $x>0$. We have
$a/r_+=\sqrt\lambda$, $2M/r_+=1+\lambda$, $c^2=\lambda(u^2-w^2)$
and $r_+\,m\Omega_H=m\sqrt\lambda/(1+\lambda)$.
Write $h=(1+\lambda)w-m\sqrt\lambda$ and
$F=2m\sqrt\lambda\,w-(1+\lambda)u^2-K$.
Then $H/r_+=h+2wx+wx^2$, $p=\Delta/r_+^2=x(x+d)$ and
\begin{align}
 \mathcal N&=\frac{U+\delta^2/4}{r_+^2}
 =(h+2wx+wx^2)^2+p(F-2u^2x-u^2x^2)+d^2/4.
 \label{eq:numerator}
\end{align}
Since $r_+^2V_1=w^2-\mathcal N/p^2$ and $dx/dr=1/r_+$, the
quotient rule gives
\begin{equation}
 \frac{dV_1}{dr}=-\frac{P(x)}{r_+^3p^3},\qquad
 P(x)=p\frac{d\mathcal N}{dx}-2\frac{dp}{dx}\mathcal N .
 \label{eq:polynomial}
\end{equation}
The sign of $V_1'$ on $x>0$ is the opposite of the sign of $P$.
For explicit coefficients write $\mathcal N=\sum_{j=0}^4 n_jx^j$.
Collecting terms in Eq.~\eqref{eq:numerator} gives
\begin{align*}
 n_0&=h^2+d^2/4,\qquad n_1=4wh+dF,\\
 n_2&=4w^2+2wh+F-2du^2,\qquad
 n_3=4w^2-(2+d)u^2,\qquad n_4=w^2-u^2 .
\end{align*}
Each $n_jx^j$ contributes $n_j[(j-4)x^{j+1}+d(j-2)x^j]$ to $P$.
The $x^5$ coefficient therefore vanishes. Writing
$P=Ax^4+Bx^3+Cx^2+Dx+E$ yields
\begin{equation}
\begin{aligned}
 A&=2dn_4-n_3=(1+\lambda)(u^2-2w^2),\\
 B&=dn_3-2n_2=2K+(3+2\lambda-\lambda^2)u^2-8(1+\lambda)w^2,\\
 C&=-3n_1=6(1+\lambda)w(m\sqrt\lambda-2w)+3d[(1+\lambda)u^2+K],\\
 D&=-dn_1-4n_0,\\
 E&=-2dn_0=-2d(h^2+d^2/4).
\end{aligned}
\label{eq:coefficients}
\end{equation}
The constant coefficient is strictly negative, including at $h=0$.
Using Eq.~\eqref{eq:angular-bound} with $\ell\ge m$ gives
\[
 F\le 2m\sqrt\lambda\,w-(1+\lambda)u^2-m(m+1)+\lambda(u^2-w^2)
 =-u^2-(m-\sqrt\lambda\,w)^2-m<0.
\]
For $0<\omega\le m\Omega_H$ one has $h\le0$, and hence
\begin{equation}
 n_1=4wh+dF<0,\qquad C>0,\qquad E<0 .
 \label{eq:signs}
\end{equation}
These two coefficients give a direct way to study positive roots without
counting roots between the horizons.

\section{A barrier above the mass threshold}\label{sec:converse}

An exterior maximum can be located indirectly by proving that the potential
exceeds its asymptotic value at an explicit radius. This construction works
for every subextremal spin with $0<\omega\le m\Omega_H$ and $\omega<\mu$.
It also gives the exact count of stationary points for $1<Y=\mu^2/\omega^2<2$.

Write $\delta=r_+-r_->0$. Substituting
$\omega(r^2+a^2)-am=\omega\Delta+(2Mr\omega-am)$ in the radial equation
cancels the terms linear in $am\omega$ and yields
\begin{equation}\label{eq:converse-id}
 \Delta(V_1-\mu^2)= K_{\ell m}+2Mr(\mu^2-2\omega^2)
       -\frac{(2Mr\omega-am)^2+\delta^2/4}{\Delta}.
\end{equation}
The square in the numerator vanishes at $r_0=am/(2M\omega)\ge r_+$.
At synchronization $r_0=r_+$, where division by $\Delta$ would be singular.
Moving a distance $\delta/2$ outward from $r_0$ gives
\begin{equation}
 r_b=r_0+\delta/2,\qquad
 \Delta_b=(r_b-r_+)(r_b-r_-)\ge 3\delta^2/4,\qquad
 2Mr_b\omega-am=M\delta\omega.
\end{equation}
With $\lambda=r_-/r_+$, synchronization or strict superradiance implies
$2M\omega\le m\sqrt{\lambda}$. Consequently the subtracted fraction is
bounded above by $(4M^2\omega^2+1)/3\le(m^2\lambda+1)/3$.
The angular inequality $K_{\ell m}\ge m(m+1)-a^2(\mu^2-\omega^2)$ gives
\begin{align}
 K_{\ell m}+2Mr_b(\mu^2-2\omega^2)
 &\ge m(m+1)+(2Mr_b-a^2)(\mu^2-\omega^2)-2Mr_b\omega^2\\
 &>m(m+1)-2Mr_b\omega^2,
\end{align}
since $2Mr_b-a^2>2Mr_+-a^2=r_+^2$. For the remaining term,
\begin{equation}
 2Mr_b\omega^2=am\omega+M\delta\omega^2
 \le m^2\frac{\lambda(3-\lambda)}{2(1+\lambda)}
 =\frac{m^2}{2}\left[1-\frac{(1-\lambda)^2}{1+\lambda}\right].
\end{equation}
Combining the bounds in \eqref{eq:converse-id} proves
\begin{equation}\label{eq:barrier}
 \Delta_b[V_1(r_b)-\mu^2]>m^2/6+m-1/3>0.
\end{equation}
Thus $r_b$ is a point on a barrier above both $\mu^2$ and $\omega^2$.
Its construction does not require locating the maximum.

\paragraph{Two extrema for $1<Y<2$.}\label{prop:highq}
The potential rises from $-\infty$ at $r_+$ and reaches a value greater
than $\mu^2$ at $r_b$. For $Y<2$ it approaches $\mu^2$ from below and
has positive derivative at large radius. The mean value theorem gives
a point with negative derivative beyond $r_b$, between two points with
positive derivative. Therefore a maximum precedes a minimum.
For $Y<2$ the coefficient sequence of $P$ has $A<0$, $C>0$
and $E<0$ by Eqs.~\eqref{eq:coefficients} and \eqref{eq:signs}.
These signs persist at synchronization, where $n_1=dF<0$.
The sequence has exactly two variations for either sign of $B$ or
$D$ (zeros are discarded). Descartes' rule bounds the positive root
count, including multiplicities, by two. The maximum and minimum
exhaust this count and are simple.
The minimum lies below $\mu^2$ by the sign of the
asymptotic correction. Whether it lies below $\omega^2$ requires a
separate test.

At $Y=2$ the $1/r$ term vanishes. Equation~\eqref{eq:converse-id}
then gives $V_1-\mu^2=(K_{\ell m}-4M^2\omega^2)/r^2+O(r^{-3})$.
If $K_{\ell m}<4M^2\omega^2$, the far derivative remains positive
and the same argument gives two simple exterior extrema.
In polynomial language the numerator has degree three and its leading
coefficient is negative.

\subsection{A test for a minimum at specified parameters}\label{sec:pointwise}

The preceding results can be organized into a test at a \emph{given} $(\lambda,u,w,\ell,m)$ in
the sector $0<w\le m\sqrt\lambda/(1+\lambda)$, $0<w<u$. Throughout, a well means a strict local
minimum of $V_1$ in $x>0$. We treat a well below the probe energy separately. Let $\mathfrak
D_4$ denote the discriminant of $P$ when $A\ne0$.
\begin{center}
\begin{tabular}{ll}
\toprule
Frequency range & Necessary and sufficient condition for a well\\
\midrule
$1<Y<2$ & Always present\\
$Y=2$ & $B<0$\\
$Y>2$ & $B<0$ and $\mathfrak D_4>0$\\
\bottomrule
\end{tabular}
\end{center}
For $Y=2$, $B=2(K-4M^2\omega^2)$, and the preceding argument covers $B<0$. Whenever $Y\ge2$ and
$B\ge0$, $(P/x)'=3Ax^2+2Bx+C-E/x^2>0$, with limits of $P/x$ of opposite signs at zero and
infinity. Its unique crossing gives a maximum.

For $Y>2$, $B<0$, the descending coefficients of $P(-x)$ have signs $(+,+,+,\pm,-)$, with zeros
omitted. There is exactly one negative root counted with multiplicity, by Descartes' rule and
the opposite signs at $-\infty$ and zero. In fact $P(-d)=2d\mathcal N(-d)>0$ since $\mathcal
N(-d)$ is a square plus $d^2/4$. Thus the negative root lies between the horizons. There is
also a positive root since $P(0)<0$ and $P(+\infty)>0$. For distinct roots $x_j$, $\mathfrak
D_4=A^6\prod_{i<j}(x_i-x_j)^2$ is negative for two real roots and a conjugate pair, because the
square of the conjugate difference is negative and the remaining paired factors are positive.
It is positive for four real roots. With one negative root this means three simple positive
roots, giving a maximum, a minimum and a maximum. At zero discriminant the remaining three
roots counted with multiplicity cannot supply three sign changes on the exterior. A double root
is tangential, and a triple positive root produces a flat maximum. This proves the table.

\subsection{How the count can change}

At a finite stationary radius $x_t>0$, $V_1''=-P'(x_t)/(r_+^4[x_t(x_t+d)]^3)$. The sign
classifies simple extrema. A finite collision satisfies $P=P'=0$, or, after solving for $D$ and
substituting back,
\begin{equation}
 D=-4Ax_t^3-3Bx_t^2-2Cx_t,\qquad E=3Ax_t^4+2Bx_t^3+Cx_t^2 .
\end{equation}
For a smooth path with parameter $s$, a generic fold requires $P_{xx}P_s\ne0$ at the collision,
with $P_s$ including the variation of the angular eigenvalue. Taylor expansion gives
$(x-x_t)^2\sim-2P_s(s-s_t)/P_{xx}$ on the side with two roots. A resultant detects a common
root without fixing its location. One must retain the condition $x_t>0$ and use the actual
polynomial degree.

There is a separate transition at infinity. Inverting the radial variable, $z=1/x$, gives
$z^4P(1/z)=A+Bz+Cz^2+Dz^3+Ez^4$. At $A=0$, $B\ne0$, the root at $z=0$ moves as $z=-A/B+O(A^2)$
for a smooth transverse crossing, with $B$ evaluated along the path. Hence $x\sim-B/A$ on the
side with $-A/B>0$. At $A=B=0$ the zero at infinity is multiple, so this scaling does not
apply. For subextremal spin the sign of $E$ precludes a collision at the horizon. At
extremality $E=0$ and one must remove the factor $x$ before interpreting any positive roots.
These distinctions explain why a finite double root cannot describe every change in the well
count.

\section{The sharp threshold at fixed angular mode}
\label{sec:uniform}

Hold $(\ell,m)$ and the ratio $Y=\mu^2/\omega^2=q^{-2}$ fixed.
Vary the horizon ratio $\lambda$ and the scale $w$, always setting
$u=\sqrt{Y}\,w$. In the sector considered here the admissible parameters
satisfy
\begin{equation}
 Y\ge 2,\qquad 0<\lambda<1,\qquad
 0<w\le \frac{m\sqrt{\lambda}}{1+\lambda}.
 \label{eq:uniform-domain}
\end{equation}
Equality in the last bound is synchronization. We ask whether \emph{every}
such trial has a single exterior maximum. The answer can be obtained from
one angular eigenvalue at the limiting parameters $\lambda=1$, $w=m/2$.
Define
\begin{equation}
 t_0=\frac{m^2}{4}(Y-1),\qquad
 b_{\ell m}(Y)=2K_{\ell m}(t_0)+m^2(Y-4).
 \label{eq:b-def}
\end{equation}
Here $t_0$ is the squared spheroidal parameter. The limiting polynomial
has cubic coefficient $b_{\ell m}(Y)$.

\begin{theorem}\label{thm:uniform}
Fix integers $\ell\ge m\ge1$ and $Y\ge2$.
The following two assertions are equivalent.
\begin{enumerate}
\item $b_{\ell m}(Y)\ge0$.
\item Every trial in \eqref{eq:uniform-domain} has exactly one
exterior stationary point of $V_1$, a simple maximum.
\end{enumerate}
When $b_{\ell m}(Y)<0$, strictly superradiant
subextremal trials at this same $(\ell,m,Y)$ can be chosen arbitrarily
close to extremality and synchronization. They have three simple
exterior stationary points for $Y>2$ (maximum, minimum, maximum)
and two for $Y=2$ (maximum, minimum).
\end{theorem}

\begin{proof}
\emph{The sign test at a given spin.}
In \eqref{eq:coefficients}, $A=(1+\lambda)w^2(Y-2)\ge0$,
$C>0$ and $E<0$ by \eqref{eq:signs}. If $B\ge0$, the coefficients
of $P$ in descending order have one change of sign after zeros are
omitted, for either sign of $D$. Descartes' rule counts one positive
root with multiplicity. An elementary version of the argument divides
$P$ by $x$ and differentiates on $x>0$,
\begin{equation}
 \left(\frac{P(x)}{x}\right)'=3Ax^2+2Bx+C-\frac{E}{x^2}>0.
 \label{eq:spin-local}
\end{equation}
Since $P(x)/x$ tends to $-\infty$ at zero and to $+\infty$ at
infinity (even if $A=B=0$), its root is simple. The sign of $V_1'$
is opposite to that of $P$, giving a maximum.

\emph{A lower bound for $B$.}
For $2\le Y\le3$, write
\begin{equation}
 B=2K_{\ell m}(c^2)+w^2 f_Y(\lambda),\qquad
 f_Y(\lambda)=Y(3+2\lambda-\lambda^2)-8(1+\lambda).
\end{equation}
The inequality $2\sqrt{\lambda}\le1+\lambda$ gives $w\le m/2$,
hence $c^2=\lambda w^2(Y-1)\le t_0$. The angular monotonicity in
\eqref{eq:angular-lipschitz} gives $K_{\ell m}(c^2)\ge K_{\ell m}(t_0)$.
For the remaining term,
\begin{align}
 f_Y(\lambda)-f_Y(1)
   &=(1-\lambda)\,[8-Y(1-\lambda)]>0,\\
 w^2 f_Y(\lambda)&>w^2 f_Y(1)
       \ge \tfrac{m^2}{4} f_Y(1)=m^2(Y-4),
\end{align}
where $f_Y(1)=4(Y-4)<0$ determines the direction of the second
inequality. Thus $B>b_{\ell m}(Y)$, including when $b_{\ell m}(Y)=0$.
For $Y\ge3$, use \eqref{eq:angular-bound} and $2m^2\ge8w^2$ directly,
\begin{align}
 B&\ge2\ell(\ell+1)+\big[(3-\lambda^2)Y-8-6\lambda\big]w^2\nonumber\\
  &\ge2m+\big[(3-\lambda^2)Y-6\lambda\big]w^2>0.
 \label{eq:b-pure}
\end{align}
The bracket is at least $3(1-\lambda)(3+\lambda)>0$.
At the limiting parameters the angular bound also gives
\begin{equation}
 b_{\ell m}(Y)\ge 2\ell(\ell+1)+\tfrac12 m^2(Y-7)
              \ge 2m+\tfrac12 m^2(Y-3).
 \label{eq:b-lower}
\end{equation}
In particular $b_{\ell m}(Y)>0$ for $Y\ge3$. These sign bounds
prove sufficiency.

\emph{Construction when $b=b_{\ell m}(Y)<0$.}
Extend the coefficients continuously to $\lambda=1$, where the
angular continuity follows from \eqref{eq:angular-lipschitz}. Set
$w_s=(m-s)/2$ for $0<s<m$ and $u_s=\sqrt Y\,w_s$. At the
limiting spin $E=0$ and \eqref{eq:coefficients} gives
\begin{equation}
 P(x)=xQ_s(x),\qquad
 Q_s(x)=A_sx^3+B_sx^2+12w_s s x-4s^2,
 \qquad A_s=2w_s^2(Y-2).
 \label{eq:detune}
\end{equation}
As $s\downarrow0$, $A_s\to A_0=m^2(Y-2)/2$ and $B_s\to b$.
The term $12w_s s x$ dominates the negative constant at the scale
$x=s/m$ in the following precise sense,
\begin{equation}
 \frac{Q_s(s/m)}{s^2}
   =\frac{A_s s}{m^3}+\frac{B_s}{m^2}+\frac{12w_s}{m}-4
   \longrightarrow \frac{b}{m^2}+2>0,
 \label{eq:detune-small}
\end{equation}
using $b/m^2\ge-1/2+2/m$ from \eqref{eq:b-lower}.
Choose a fixed $x_*>0$ such that $A_0x_*+b<0$, which is possible
even at $Y=2$, where $A_0=0$. Then
\begin{equation}
 Q_s(x_*)\longrightarrow x_*^2(A_0x_*+b)<0.
\end{equation}
Fix $s$ sufficiently small that $s/m<x_*$, $B_s<0$ and the two
strict signs hold. At fixed $w=w_s$ and $u=u_s$, take $\lambda<1$
sufficiently close to one. Continuity preserves $B<0$,
$P(s/m)>0$ and $P(x_*)<0$. It also preserves strict superradiance,
since its upper endpoint tends to $m/2>w_s$. At $x=0$ the
subextremal value is strictly negative. Thus there is a positive
root in each of $(0,s/m)$ and $(s/m,x_*)$. For $Y>2$, $A>0$
gives a third in $(x_*,\infty)$. In descending order the coefficients
have at most three changes of sign for $Y>2$, or two for $Y=2$,
where $A=0$. The disjoint intervals saturate these bounds, so
all the roots are simple. The alternating signs of $-P$ give the
stated order of the extrema. Fixing $s$ \emph{before} moving away
from $\lambda=1$ ensures that no root of the limiting polynomial at
the horizon is counted in the exterior.
\end{proof}

The necessity argument varies the field mass as well as the spin at a
fixed frequency ratio. Its counterexamples test the assertion quantified
over \eqref{eq:uniform-domain}. At $Y>2$ their masses approach
$\mu/(m\Omega_H)=\sqrt Y>\sqrt2$ in the joint limit. At $Y=2$, every
strictly superradiant trial satisfies $\mu<\sqrt2\,m\Omega_H$. If
$b_{\ell m}(2)<0$, fix one subextremal example at $Y=2$. Increasing
$Y$ slightly at fixed $w,\lambda$ preserves the strict mass bound and
the opposite signs at the two test radii by continuity. The positive
leading coefficient then gives the third root at a larger radius.
Thus the sector $\mu<\sqrt2\,m\Omega_H$ itself admits a minimum for
some $Y>2$, even though $V_1'<0$ at large radius.

\subsection{Computing the threshold and its sharp limit}
For $Y_2>Y_1\ge2$ let $\Delta Y=Y_2-Y_1$.
The squared angular parameter increases by $m^2\Delta Y/4$.
Equation~\eqref{eq:angular-lipschitz} applied to \eqref{eq:b-def}
therefore yields
\begin{equation}
 \tfrac12m^2\Delta Y\le b_{\ell m}(Y_2)-b_{\ell m}(Y_1)
                  \le m^2\Delta Y.
 \label{eq:b-slope}
\end{equation}
The function is continuous and strictly increasing. Since $b_{\ell m}(3)>0$,
the threshold is well defined by
\begin{equation}
 Y_{\ell m}=
 \begin{cases}
 2 & \text{if } b_{\ell m}(2)\ge0,\\
 \text{the unique zero of } b_{\ell m} \text{ in }(2,3)
      & \text{if } b_{\ell m}(2)<0.
 \end{cases}
 \label{eq:ycrit}
\end{equation}
For $Y\ge2$ the uniform criterion is $Y\ge Y_{\ell m}$. To find the
nontrivial threshold one can bisect $[2,3]$ using angular eigenvalue
bounds. If an evaluation encloses $b$ in an interval containing zero,
\eqref{eq:b-slope} bounds the distance to the zero by twice the
largest absolute endpoint divided by $m^2$.

At $Y=2$, \eqref{eq:b-lower} is nonnegative for $m\le4$, giving
$Y_{\ell m}=2$ for all such modes. For any fixed $m$ the lowest
angular eigenvalue is $K_{mm}$, so it suffices to examine $\ell=m$ to
find the largest $Y_{\ell m}$. The spherical eigenfunction $S\propto
\sin^m\theta$ is an admissible Rayleigh trial for this lowest eigenvalue.
Writing $I_k=\int_0^\pi\sin^k\theta\,d\theta$, integration by parts
gives $I_{k+2}=(k+1)I_k/(k+2)$, hence
\begin{equation}
 \langle\sin^2\theta\rangle=\frac{I_{2m+3}}{I_{2m+1}}
                  =1-\frac{1}{2m+3}.
\end{equation}
The spherical part of the Rayleigh quotient is $m(m+1)$.
Combining the trial upper bound with \eqref{eq:angular-bound} gives
\begin{align}
 m(m+1)-t_0 &\le K_{mm}(t_0)
      \le m(m+1)-t_0+\frac{t_0}{2m+3},\label{eq:trial}\\
 \frac{Y-3}{2}+\frac{2}{m}
 &\le\frac{b_{mm}(Y)}{m^2}
 \le\frac{Y-3}{2}+\frac{2}{m}
                     +\frac{Y-1}{2(2m+3)}.\label{eq:trial-b}
\end{align}
At $Y=2$ the upper bound is negative for $m=5$ and decreases with
$m$. Thus $m=5$ is the first azimuthal index admitting a failure of
the uniform criterion on $Y\ge2$. For each fixed $2\le Y<3$ the
upper bound is negative for sufficiently large $m$. Since $b_{mm}(3)>0$,
the thresholds tend to $3$ from below. More explicitly, inserting
$Y=Y_{mm}$ into \eqref{eq:trial-b} and solving the two linear
inequalities gives
\begin{equation}
 3-\frac{5+6/m}{m+2}\le Y_{mm}\le 3-\frac{4}{m},\qquad m\ge5.
\end{equation}
Consequently the sharp bound ensuring a single maximum throughout
\eqref{eq:uniform-domain} for every angular mode is
\begin{equation}
 Y\ge3\qquad\Longleftrightarrow\qquad 0<q\le 1/\sqrt{3}.
 \label{eq:uniform-all}
\end{equation}
Every finite mode admits a larger frequency interval. Sharpness of the
common bound is witnessed by a sequence with $\ell=m$ increasing
and spins approaching extremality.

\section{When a well can support a synchronized cloud}\label{sec:cloud}

A minimum of $V_1$ can lie above the trial energy $\omega^2$, as the two examples in
Appendix~\ref{sec:examples} illustrate. Even a minimum below that energy only gives an interval
where the squared local wave number is positive. A cloud requires a solution of the radial
equation with both endpoint conditions. We can test all three properties in the same
$(\ell,m,Y)$ family.

\subsection{The radial form at synchronization}

Fix $Y\ge2$ and $\ell\ge m\ge1$. Vary $\lambda$ and keep $\omega=m\Omega_H$, so
$w=m\sqrt{\lambda}/(1+\lambda)$, $u=\sqrt Y\,w$ and $c^2=\lambda(Y-1)w^2$. At fixed $M$ this
prescription varies the field mass. Write $p=x(x+d)$, $F_\lambda=U/\Delta$ and $K=K_{\ell
m}(c^2)$. Dividing the original radial equation by $\Delta$ gives $(p R_x)_x+F_\lambda R=0$. To
simplify $F_\lambda$, split $\omega(r^2+a^2)-am=\omega\Delta+(2Mr\omega-am)$. Squaring,
dividing by $\Delta$, and collecting the terms linear in $r$ gives
\begin{equation}
 F_\lambda=(\omega^2-\mu^2)\Delta+2Mr(2\omega^2-\mu^2)-K
                  +\frac{(2Mr\omega-am)^2}{\Delta}.
\end{equation}
Since $2Mr_+\omega=am$, the last numerator is $a^2m^2x^2$. Thus
\begin{equation}\label{eq:syncF}
 F_\lambda=-K-(Y-1)w^2p-(Y-2)(1+\lambda)w^2(1+x)
                  +m^2\lambda\frac{x}{x+d}.
\end{equation}
The limit $\lambda\to1$ at fixed $x>0$ is
\begin{equation}\label{eq:throatF}
 F_1(x)=-\frac{b_{\ell m}(Y)}{2}
             -\frac{m^2}{2}(Y-2)x-\frac{m^2}{4}(Y-1)x^2.
\end{equation}
The convergence is uniform on any compact interval away from $x=0$. Taking $x\to0$ first in
\eqref{eq:syncF} removes the last term. The order of limits matters.

\begin{corollary}\label{cor:pocket}
For $Y\ge2$, some subextremal strictly superradiant trial at fixed $(\ell,m,Y)$ has an exterior
interval with $V_1<\omega^2$ separated from the horizon by $V_1>\omega^2$ if and only if
$b_{\ell m}(Y)<0$.
\end{corollary}
\begin{proof}
If $b\equiv b_{\ell m}(Y)\ge0$, Theorem~\ref{thm:uniform} gives a single maximum, followed by a
decrease to $\mu^2>\omega^2$. If $b<0$, choose a fixed small $x_0>0$ with $F_1(x_0)>0$. At
synchronization and sufficiently near extremality, $F_\lambda(x_0)>0$. The exact relation
$r_+^2(\omega^2-V_1)=F_\lambda/p+d^2/(4p^2)$ then gives $V_1(x_0)<\omega^2$. At the barrier
point in Sec.~\ref{sec:converse}, $x=d/2<x_0$ at synchronization, and $V_1>\mu^2$. At infinity
$V_1\to\mu^2$. Holding this subextremal spin fixed, decrease $w$ slightly and set
$u=\sqrt{Y}\,w$. By continuity the two strict inequalities at the same two radii persist. There
is now an allowed pocket beyond the barrier for a strictly superradiant trial.
\end{proof}

\subsection{The threshold for the boundary value problem}

\begin{theorem}\label{thm:cloud}
Fix $\ell\ge m\ge1$ and $Y\ge2$. There exists a subextremal spin with a nonzero
horizon-regular, exponentially decaying synchronized scalar mode of mass $\mu=\sqrt
Y\,m\Omega_H$ if and only if
\begin{equation}\label{eq:cloudcrit}
 b_{\ell m}(Y)<-\tfrac12 .
\end{equation}
When the inequality holds there is a sequence of such spins tending to extremality. The mass
follows the stated synchronization prescription along the sequence.
\end{theorem}

\begin{proof}
\emph{Exclusion.}
For $2\le Y\le3$, $c^2\le t_0$ and angular monotonicity give $K\ge K_{\ell m}(t_0)$. Drop the
nonpositive quadratic term in \eqref{eq:syncF}, replace $1+x$ by 1 in the third term and use
$x/(x+d)<1$ in the last. The result is
\begin{equation}
 F_\lambda<-K_{\ell m}(t_0)+m^2\lambda\Big(1-\frac{Y-2}{1+\lambda}\Big)
                  <-b/2 .
\end{equation}
The second strict inequality follows by subtracting the factor of $m^2$ from $(4-Y)/2$. The
difference is $(1-\lambda)[1-(Y-2)/(2(1+\lambda))]>0$. For $Y\ge3$ use $K\ge
m(m+1)-\lambda(Y-1)w^2$ directly. This gives $F_\lambda<-m(m+1)+m^2\lambda+(2+\lambda-Y)w^2<0$.

Multiplication of the radial equation by $\overline R$ and integration by parts yield
\begin{equation}\label{eq:form}
 \mathcal Q_\lambda[R]=\int_0^\infty (p|R_x|^2-F_\lambda|R|^2)\,dx=0
\end{equation}
for a cloud. The boundary term $p\overline R R_x$ vanishes at zero by regularity and at
infinity by decay. Expanding a square gives the Hardy inequality in the required normalization,
\begin{equation}
 \int_0^\infty |xR_x+R/2|^2dx
 =\int_0^\infty x^2|R_x|^2dx-\tfrac14\int_0^\infty |R|^2dx ,
\end{equation}
since $[x|R|^2]_0^\infty=0$. As $p\ge x^2$, for $2\le Y\le3$ the form on a nonzero candidate is
strictly larger than $(1/4+b/2)\|R\|_2^2$. This excludes $b\ge-1/2$, including equality. For
$Y\ge3$, $F_\lambda<0$ suffices, and $b>0$ by the angular bound.

\emph{A negative trial subspace.}
Suppose $b<-1/2$, so $2\le Y<3$. Define $\gamma^2=-(1/4+b/2)>0$, $t=\log x$ and
$R=x^{-1/2}f(t)$ with compactly supported $f$. Then $dx=x\,dt$, $xR_x=x^{-1/2}(f'-f/2)$ and
$\|R\|_2=\|f\|_2$. For the limiting form with $p=x^2$, integration of the cross term gives
\begin{equation}
 \mathcal Q_1[R]=\int_{\mathbb R}\left[|f'|^2+
 \left(-\gamma^2+\tfrac12 m^2(Y-2)e^t+\tfrac14 m^2(Y-1)e^{2t}\right)|f|^2\right]dt .
\end{equation}
Take $f=\sin(\pi(t-T)/L)$ on $[T,T+L]$, extended by zero. Its kinetic energy divided by its
squared norm is $\pi^2/L^2$. Choose $L$ with $\pi^2/L^2<\gamma^2/3$, then $T$ sufficiently
negative that the two exponential terms sum to less than $\gamma^2/3$ throughout the support.
The quotient is less than $-\gamma^2/3$. For any finite integer $N$, place $N$ such intervals
to the left with disjoint supports. The corresponding functions span an $N$-dimensional
negative subspace. Their supports in $x$ stay a positive distance from zero for each fixed $N$.
Coefficient convergence there preserves strict negativity for $\lambda<1$ sufficiently close to
1. This argument uses the extremal coefficients to construct compact trials only.

\emph{Crossings at interior spins.}
For clarity we give the compactness and continuity details needed to convert these trials into
modes. In $L^2(dx)$ take the form domain of locally absolutely continuous functions on
$(0,\infty)$ with
\begin{equation}
 \|R\|_{\mathcal D}^2=\int_0^\infty\left[x(1+x)|R_x|^2+(1+x^2)|R|^2\right]dx<\infty.
\end{equation}
This weighted Sobolev space is complete by local completeness and convergence of the weighted
terms. On a compact subinterval $J\subset(0,1)$ of spins, $p$ is uniformly comparable with
$x(1+x)$, and $-F_\lambda=(Y-1)w^2 x^2+O_J(1+x)$ with a uniformly positive leading coefficient.
Adding a fixed multiple of $\|R\|_2^2$ to the form therefore gives a norm squared uniformly
equivalent to $\|R\|_{\mathcal D}^2$. At large $x$ the $x^2$ weight controls the tail by
$X^{-2}\|R\|_{\mathcal D}^2$ beyond $X$. At the origin, setting $x=\rho^2$ identifies
$\int_0^1(|R|^2+x|R_x|^2)dx$ with the radial $H^1$ norm on a disk up to constant factors.
Indeed the two integrals have measures $2\rho\,d\rho$ and $\rho\,d\rho/2$ for the function and
its $\rho$ derivative. Compact Sobolev embedding on the disk and on bounded interior intervals
gives a compact embedding $\mathcal D\hookrightarrow L^2$. The form domain allows functions
that are constant near the origin.

The closed, lower bounded form thus has discrete eigenvalues $e_1(\lambda)\le
e_2(\lambda)\le\cdots$ tending to infinity, given by the min--max principle. On $J$, the
variation of the form is bounded by $C_J|\lambda-\lambda'|\|R\|_{\mathcal D}^2$. This follows
from the explicit $p,F_\lambda$, the bounded derivative of $x/(x+d)$ on $J$, and the angular
Lipschitz bound. Applying the two-sided inequality to the shifted positive forms in the
min--max quotients gives continuity of each $e_j$. For small positive $\lambda$, $F_\lambda\le
-K+m^2\lambda<0$ uniformly in $x$, since $K\to\ell(\ell+1)$. All $e_j$ are positive there. For
spins sufficiently close to 1, $e_N<0$ by the negative subspace. Each $e_N$ therefore has a
zero at an interior spin.

At a zero, the weak eigenfunction solves the radial ODE on the open interval by regularity. At
zero the repeated indicial root at synchronization gives a regular and a logarithmic solution.
The latter has divergent $\int_0^1 x|R_x|^2dx$. At infinity the growing solution violates
square integrability. Hence the zero eigenfunction is a cloud. The regular solution spans a
one-dimensional space, so distinct indices have distinct crossing spins. Uniform comparison
with the fixed domain norm on $J$ forces $e_N\to+\infty$ uniformly on $J$ as $N\to\infty$, by
the same min--max principle. With positivity at small spin, the crossing spins must accumulate
at 1. No continuity of the operator at $\lambda=1$ is required.
\end{proof}

\subsection{Origin and size of the gap}

On the extremal synchronized equation, inserting $R=x^s$ in the leading terms of $(x^2
R_x)_x+F_1 R=0$ gives $s(s+1)-b/2=0$. Its powers are $s=-1/2\pm\sqrt{1/4+b/2}$, in agreement
with the extremal radial indices in Ref.~\cite{r19}. The sign of $b$ controls the local allowed
region. Complex powers set in only for $b<-1/2$. In $t=\log x$ this is precisely the sign
change of the limiting potential after the kinetic energy is put in its flat measure. The proof
above explains how the local exponent controls a global existence problem when spin may vary.

In the range $-1/2\le b<0$ there are superradiant trials with an allowed pocket, and the
synchronized problem has no cloud at any subextremal spin of that ratio and angular mode. This
range is nonempty. For $\ell=m=5$, the $\sin^m\theta$ trial bound gives $b(2)\le
2m-m^2/2+m^2/[2(2m+3)]<-1/2$, while $b(3)>0$. Continuity gives both crossing values. If $Y_c$
and $Y_p$ solve $b(Y_c)=-1/2$ and $b(Y_p)=0$, the angular Lipschitz inequalities of
Sec.~\ref{sec:uniform} give
\begin{equation}
 \frac{1}{2m^2}\le Y_p-Y_c\le\frac{1}{m^2}.
\end{equation}
The gap shrinks with $m$ in this variable. It resolves two thresholds that coincide at leading
order in the large-$m$ limit.

\subsection{Ordering the cloud spins}\label{sec:ordering}

The negative subspaces give existence for each radial index. To locate
and count the crossings we need to know the direction in which an
eigenvalue passes through zero.

\begin{corollary}\label{cor:ordering}
Fix $(\ell,m,Y)$ with $Y\ge2$ and $b_{\ell m}(Y)<-1/2$.
For each index $j\ge1$ there is exactly one spin ratio $\lambda_j$
with $e_j(\lambda_j)=0$. These ratios exhaust the cloud spins and
satisfy $0<\lambda_1<\lambda_2<\cdots\to1$.
For fixed $(\ell,m)$ with $b_{\ell m}(2)<-1/2$, let $Y_c$ solve
$b_{\ell m}(Y_c)=-1/2$. Each $\lambda_j(Y)$ is continuous and strictly
increasing for $2\le Y<Y_c$, and tends to 1 as $Y\uparrow Y_c$.
\end{corollary}
\begin{proof}
In the existence range $Y<3$ and $c^2\le t_0<m^2/2$.
Thus $K\ge\ell(\ell+1)-c^2>m^2/2$. The squared angular parameter
$c^2=(Y-1)m^2\lambda^2/(1+\lambda)^2$ increases with $\lambda$,
so $K$ is nonincreasing. Divide $\mathcal Q_\lambda$ by $\lambda$.
The kinetic coefficient $p/\lambda=x(1+x)/\lambda-x$ decreases
with $\lambda$. The potential coefficient from Eq.~\eqref{eq:syncF} is
\begin{equation}
 -\frac{F_\lambda}{\lambda}
 =\frac{K}{\lambda}
   +\frac{(Y-1)m^2p}{(1+\lambda)^2}
   +\frac{(Y-2)m^2(1+x)}{1+\lambda}
   -\frac{m^2x}{x+d}.
 \label{eq:scaled-form}
\end{equation}
Each term is nonincreasing since $p$ and $d$ decrease, $Y\ge2$ and
$K>0$. The first term drops by at least
$(m^2/2)(1/\lambda_a-1/\lambda_b)$ when $\lambda_a<\lambda_b$.
Integrating against $|R|^2$ and applying min--max on the common domain
gives
\begin{equation}
 \frac{e_j(\lambda_b)}{\lambda_b}
 \le\frac{e_j(\lambda_a)}{\lambda_a}
 -\frac{m^2}{2}\left(\frac1{\lambda_a}-\frac1{\lambda_b}\right).
 \label{eq:unique-cross}
\end{equation}
This proves uniqueness. At a zero of $e_j$, simplicity of the regular
radial solution gives $e_{j+1}>0$, so its zero lies at a larger spin.
Conversely, a regular decaying solution belongs to the form domain
and solves the weak equation against every element of it. Indeed,
each test function $g$ in the domain satisfies
$|g(x)|=O(1+\sqrt{|\log x|})$ near zero by Cauchy--Schwarz applied to
$\int_x^1 g'(s)\,ds$ with weight $s$. It is bounded at infinity
by the same argument with weight $s^2$ on $[1,x]$.
Thus $p R_x\overline g$ vanishes at both ends, and integration by
parts gives the weak equation. The solution must appear at a zero
of some $e_j$.

For the ratio dependence now fix $\lambda$ and compare $Y_b>Y_a$.
The angular parameter increases by $\lambda w^2(Y_b-Y_a)$.
In Eq.~\eqref{eq:syncF} the angular Lipschitz bound then gives
\begin{align*}
 -F_\lambda(Y_b)+F_\lambda(Y_a)
 &\ge (Y_b-Y_a)w^2[p+(1+\lambda)(1+x)-\lambda]\\
 &=(Y_b-Y_a)w^2(1+x)^2.
\end{align*}
Min--max gives $e_j(\lambda,Y_b)\ge e_j(\lambda,Y_a)+(Y_b-Y_a)w^2$.
At the zero for $Y_a$ the eigenvalue for $Y_b$ is positive, so its
zero occurs at a larger $\lambda$ if $Y_b<Y_c$. Joint continuity of
$e_j$ on compact subextremal parameter intervals follows by the
same weighted form bound as in Theorem~\ref{thm:cloud}, now also
using the angular Lipschitz bound in $Y$. At any crossing the
eigenvalue has strict opposite signs at two arbitrarily nearby
bracketing spins. Joint continuity preserves these signs under a
small change in $Y$, proving continuity of $\lambda_j(Y)$.
A limit below 1 as $Y\uparrow Y_c$ would give an interior zero at
$Y_c$, excluded by Theorem~\ref{thm:cloud}.
\end{proof}

For a fixed spin the inverse branches have a direct interpretation.
A given index $j$ contributes one synchronized mass with $Y\ge2$
precisely when $b_{\ell m}(2)<-1/2$ and $\lambda\ge\lambda_j(2)$.
There are finitely many such indices at each subextremal spin.
At fixed $Y$, Eq.~\eqref{eq:unique-cross} permits a bisection in
$\lambda$ for each ordered eigenvalue once its sign is determined at
two spins.

\subsection{Rate of accumulation at extremality}\label{sec:rate}

\begin{corollary}\label{cor:rate}
For fixed $(\ell,m,Y)$ with $Y\ge2$ and $b=b_{\ell m}(Y)<-1/2$, put
$\gamma=\sqrt{-1/4-b/2}$. Then
\begin{equation}
 \#\{j:\lambda_j<\lambda\}=\frac{\gamma}{\pi}\log\frac1{1-\lambda}+O(1),
 \qquad
 \log\frac1{1-\lambda_j}=\frac{\pi}{\gamma}j+O(1).
 \label{eq:accumulation}
\end{equation}
The errors are bounded as $\lambda\uparrow1$ and $j\to\infty$,
respectively, at the stated fixed parameters.
\end{corollary}
\begin{proof}
By Corollary~\ref{cor:ordering} the count on the left equals the
number of strictly negative eigenvalues of $\mathcal Q_\lambda$.
Impose Dirichlet conditions at $x=d$ and $x=1$. The restricted form is
a direct sum on three intervals, and its negative count differs from
the original by at most two. Indeed any negative subspace loses at
most two dimensions under the two linear constraints. The inner
interval contributes a bounded count as $d\to0$. Under the unitary
rescaling $g(z)=\sqrt d\,R(dz)$ on $0<z<1$ its kinetic form is
$\int_0^1 z(z+1)|g'|^2\,dz$, and $F_\lambda(dz)$ is uniformly
bounded by Eq.~\eqref{eq:syncF}. Comparison with the fixed kinetic
operator shifted by a constant suffices, using compactness on the
disk as in Theorem~\ref{thm:cloud}. On $x>1$ we have $p\ge x^2$ and
$-F_\lambda\ge c_* x^2-C_*$ with constants $c_*>0$, $C_*>0$
independent of sufficiently small $d$, since $w^2\to m^2/4$.
The resulting fixed lower comparison form has compact embedding by
the weighted tail estimate. Thus the outer count is bounded as well.

On $d<x<1$ use the unitary transformation $R=x^{-1/2}f(t)$,
$t=\log x$. Put $s=d/x$ and $L(t)=1+s$. The transformed kinetic term is
$\int L|f'-f/2|^2dt$. Since $s'=-s$ and both endpoint values
vanish, integration of the cross term gives the form
\[
 \int_{\log d}^0(L|f'|^2-G|f|^2)\,dt,\qquad
 G=F_\lambda(x)-\tfrac14+\tfrac{s}{4}.
\]
Uniformly for $d\le x\le1$, Eq.~\eqref{eq:syncF} gives
$|G-\gamma^2|\le C(d+x+s)$. Indeed $K-K_{\ell m}(t_0)=O(d)$ by
the angular bound on differences, $w^2=m^2/4+O(d)$, $p=O(x)$
and $|x/(x+d)-1|\le s$. Also $|1/L-1|\le s$. These errors have
bounded integrals in $dt=dx/x$, since
$\int_d^1(d+x+d/x)dx/x=d\log(1/d)+2(1-d)$.

For spectral parameter $e$ shoot from the left endpoint with $f=0$
and $L f'=\gamma$. Introduce a continuous angle $\theta_e$ by
$f=\rho\sin\theta_e$, $L f'=\gamma\rho\cos\theta_e$ and
$\theta_e(\log d)=0$. The amplitude $\rho$ stays positive by
uniqueness of the initial value problem. With $(L f')'=-(G+e)f$,
differentiation gives
\[
 \theta_e'=\gamma\cos^2\theta_e/L+(G+e)\sin^2\theta_e/\gamma.
\]
At $e=0$ the integrated errors above bound
$\int_{\log d}^0 |\theta_0'-\gamma|dt$ by a constant. Thus
$\theta_0(0)=\gamma\log(1/d)+O(1)$. The terminal angle is strictly
increasing in $e$. Differentiating its equation in $e$ gives a
first-order linear equation for $\partial_e\theta_e$ with zero
initial value and forcing $\sin^2\theta_e/\gamma$, positive on an
open interval. The integrating factor is positive, giving
$\partial_e\theta_e(0)>0$. For $e<-\sup G$ the angle remains
in $(0,\pi/2)$ after leaving zero, by the derivative signs at
both endpoints of that angle interval. Dirichlet eigenvalues occur
exactly when $\theta_e(0)$ is an integer multiple of $\pi$.
The number with $e<0$ is therefore $\theta_0(0)/\pi+O(1)$.
Adding the two bounded endpoint counts proves the first formula.
At $\lambda=\lambda_j$ the strict count equals $j-1$, giving the second.
\end{proof}

This law tests the spectral criterion through the slope of
$\log[1/(1-\lambda_j)]$ versus $j$. Its coefficient is the inverse
of the imaginary part of the limiting indicial exponent, multiplied
by $\pi$. The bounded error yields a logarithmic rate. Convergence
of successive spacings would require finer control of the phase.

The coefficient also has a local complex-analytic expression. In the limiting synchronized
radial equation $x=0$ is regular singular, with exponents $-1/2\pm i\gamma$. Their difference
is nonintegral, so each Frobenius solution is a power times an analytic factor. Continuing the
two solutions once counterclockwise around zero multiplies them by $-e^{\mp2\pi\gamma}$. If
$\mathcal M$ is this monodromy matrix and $\rho(\mathcal M)$ its spectral radius,
Eq.~\eqref{eq:accumulation} implies
\begin{equation}\label{eq:monodromy}
 \lim_{\lambda\uparrow1}\frac{\#\{j:\lambda_j<\lambda\}}{\log(1/(1-\lambda))}
 =\frac{\log\rho(\mathcal M)}{2\pi^2}.
\end{equation}
The left side counts global subextremal modes. The right side can be evaluated at one extremal
regular singular point. The equality uses the bounded endpoint counts and the integrated phase
estimate. Individual crossing spins still depend on matching across the entire exterior.

\subsection{Continuing a tuned cloud into a growing mode}\label{sec:continuation}

Fix the subextremal geometry of a cloud from Theorem~\ref{thm:cloud},
and let $\omega_0=m\Omega_H$ and $v_0=\mu_0^2>\omega_0^2$.
We now vary $v=\mu^2$ at fixed $M,a,\ell,m$, allowing $\omega$ to
be complex. The local continuation argument of Shlapentokh-Rothman
\cite[Secs.~4.3--4.4]{shlap} starts with a regular, decaying real mode.
We give the derivative of the matching condition to exhibit the direction
of the crossing for the clouds obtained here.

Put $h_+=r_+^2+a^2$, $\delta=r_+-r_-$ and
\begin{equation}
 Q=K_{\ell m}\big(a^2(v-\omega^2)\big)+v(r^2+a^2)-2am\omega
      -\frac{[(r^2+a^2)\omega-am]^2}{\Delta}.
\end{equation}
The radial equation is $(\Delta R')'=QR$. Let $I$ be the ingoing solution
with unit leading coefficient in $[(r-r_+)/\delta]^{-ih_+(\omega-\omega_0)/\delta}$,
and let $D$ be the solution decaying at infinity. Choose a constant
normalization for $D$ so that at the cloud $I=D=R_0$ is real and
$R_0(r_+)=1$. The angular eigenvalue, the regular factor of $I$ and the
decaying solution continue analytically in a neighborhood of this point
\cite[App.~B, Prop.~B.1 and App.~C]{shlap}. The hypotheses are $\delta>0$,
$m\ne0$, a simple angular eigenvalue at real parameters, and a branch
with $\operatorname{Re}\sqrt{v-\omega^2}>0$, available since $v_0>\omega_0^2$.
Set $W(f,g)=\Delta(fg'-f'g)$ and $F=W(I,D)$ at any fixed exterior radius.
Then $F=0$ enforces both boundary conditions.

For $p=v,\omega$ and $X=I,D$, differentiation at the cloud gives
$(\Delta X_p')'=QX_p+Q_pR_0$ and hence
$[W(R_0,X_p)]'=Q_p R_0^2$. The boundary term $W(R_0,D_p)$ vanishes
at infinity by exponential decay, uniform locally in the parameters.
At the horizon $I_v$ is regular, while
$I_\omega=-ih_+\log[(r-r_+)/\delta]/\delta+O(1)$ has a logarithm from the ingoing
power. Thus $W(R_0,I_v)\to0$ and $W(R_0,I_\omega)\to-ih_+$.
Integrating the identities from the respective endpoints to the matching
radius and using $F_p=W(R_0,D_p)-W(R_0,I_p)$ yields
\begin{equation}
 F_v=-\mathcal A,\qquad F_\omega=ih_+-\mathcal B,\qquad
 (\mathcal A,\mathcal B)=\int_{r_+}^\infty (Q_v,Q_\omega)R_0^2\,dr .
\end{equation}
The derivatives are evaluated at $(\omega_0,v_0)$. Write $s_2$ for the
expectation of $\sin^2\theta$ in the normalized angular eigenfunction.
Differentiation of the angular eigenvalue gives
$\partial K_{\ell m}/\partial(c^2)=-s_2$ for $c^2=a^2(v-\omega^2)$.
Using $am=h_+\omega_0$ and factoring out $r-r_+$ in the last term of
$Q_\omega$ gives
\begin{align}
 Q_v &= r^2+a^2(1-s_2)>0,\\
 Q_\omega &= -2\omega_0\left[h_+-a^2 s_2+
                \frac{(r+r_+)(r^2+a^2)}{r-r_-}\right]<0 .
\end{align}
Both integrals are finite for $\delta>0$. In particular $\mathcal A>0$ and
$\mathcal B<0$. Since $F_\omega\ne0$, the implicit function theorem
produces a local branch with
\begin{equation}\label{eq:cloud-slope}
 \omega(v)=\omega_0+
 \frac{\mathcal A(-\mathcal B-ih_+)}{\mathcal B^2+h_+^2}(v-v_0)
 +O\big((v-v_0)^2\big).
\end{equation}
For $v<v_0$ sufficiently close to $v_0$ the eigenfrequency has
$0<\operatorname{Re}\omega<m\Omega_H$ and $\operatorname{Im}\omega>0$.
This argument uses the full radial boundary conditions, including the
phase of the horizon solution. The ratio $v/\omega_0^2$ changes along
the branch.

For a cloud with $Y=v_0/\omega_0^2>2$, the gap $v_0-2\omega_0^2$
is positive. Take $v_0-v$ smaller than this gap and within the local
continuation neighborhood. The growing solution then still satisfies
$\mu>\sqrt{2}\,m\Omega_H$, giving a counterexample to the universal
mass exclusion proposed in Ref.~\cite{r14}. When $Y=2$ the same
variation goes below the mass threshold. This construction determines
neither the width of the unstable interval nor the behavior of distant
spectral branches.

\section{Enclosing the thresholds and exterior roots}\label{sec:numerical}

For $\ell=m=5$ the two transition values of $Y$ differ by about
$0.0373$. For $\ell=m=50$ the difference is less than $0.0004$.
Table~\ref{tab:thresholds} resolves both values using bounds on the
infinite-dimensional angular operator. Each entry specifies a rational
interval of width $10^{-6}$. The second column concerns the uniform
exclusion of minima. The third concerns the existence of a synchronized
cloud for some spin at the specified frequency ratio. Neither column
locates the spin of an individual cloud.

\begin{table}[htbp]
\centering
\begin{tabular}{rcc}
\toprule
$\ell=m$ & $b_{mm}(Y)=0$ & $b_{mm}(Y)=-1/2$\\
\midrule
1, 4 & --- & ---\\
5  & 2.116788 & 2.079484\\
6  & 2.253026 & 2.226863\\
10 & 2.537016 & 2.527389\\
20 & 2.762157 & 2.759706\\
50 & 2.903194 & 2.902798\\
\bottomrule
\end{tabular}
\caption{Lower endpoints $y$ of open enclosures $(y,y+10^{-6})$
for the threshold ratios. A dash indicates no solution with $Y\ge2$.}
\label{tab:thresholds}
\end{table}

Here are the details of the enclosure. At fixed $m$, the lowest
regular angular eigenfunction has no nodes and is even under
$\theta\mapsto\pi-\theta$, by simplicity and reflection symmetry.
Use normalized spherical harmonics $Y_{jm}$ in this even sector,
$j=m,m+2,\ldots$. The associated Legendre recurrence gives
$\cos\theta\,Y_{jm}=g_{j+1}Y_{j+1,m}+g_jY_{j-1,m}$, with
$g_j^2=(j^2-m^2)/(4j^2-1)$ and $g_m=0$. Apply the recurrence
twice to write the matrix for $\mathcal L(s)-e$, with $s=c^2$
and trial energy $e$. Its diagonal and squared off-diagonal are
\begin{equation}
 a_j=j(j+1)-s+s(g_j^2+g_{j+1}^2)-e,\qquad
 t_j^2=s^2g_{j+1}^2g_{j+2}^2 ,
\end{equation}
where $t_j$ connects $j$ to $j+2$. The matrix is tridiagonal in
the even sector. Eliminate the first $n$ harmonics in increasing
order, forming pivots $p_m=a_m$ and
$p_j=a_j-t_{j-2}^2/p_{j-2}$. If the first nonpositive pivot is
negative, a finite trial vector has negative quadratic form and
$K_{mm}(s)<e$. A zero pivot coupled to the next harmonic gives
a two-by-two block of negative determinant, with the same conclusion.

For a lower bound, let $J=m+2n$ be the first omitted harmonic.
On that tail the operator is at least $T=J(J+1)-s-e$, since the
unperturbed diagonal is at least $J(J+1)$ and $-s\sin^2\theta\ge-s$.
For $T>0$, completing the square in the tail decreases the last
retained diagonal by at most $t_{J-2}^2/T$. Explicitly, if $v$
is the coefficient of the last retained harmonic and $z$ is the
tail vector, the combined contribution of the tail and the joining
term is bounded below by
$T\|z\|^2-2|v|t_{J-2}\|z\|\ge-t_{J-2}^2|v|^2/T$.
If all pivots are positive and $p_{J-2}>t_{J-2}^2/T$, the full
form is positive on every nonzero vector, including vectors supported
on the tail. Applying this to the ground state gives $K_{mm}(s)>e$.

For a threshold $b_{mm}(Y)=b_0$, use $s=m^2(Y-1)/4$ and
$e=[b_0-m^2(Y-4)]/2$. At rational $Y$ the tests involve only rational
numbers. Fourteen retained harmonics suffice for opposite signs at
the two endpoints of every reported interval. Monotonicity of $b_{mm}$
then gives uniqueness. Both signs also agree with the independent
evaluation $K_{mm}(s)=\texttt{pro\_cv}(m,m,\sqrt{s})-s$ in SciPy.

\begin{table}[htbp]
\centering
\small
\begin{tabular}{rccrrrc}
\toprule
$m$ & $\lambda$ & $Y$ & $x_{\rm max,1}$ & $x_{\rm min}$ &
$x_{\rm max,2}$ & $V_{1,\rm min}-\omega^2$\\
\midrule
1 & $1/2$ & $1.001$ & 0.137839 & 16.8914 & --- & $-$\\
1 & $1/2$ & $1.9$   & 0.131213 & 177.076 & --- & $+$\\
1 & $1/2$ & $1.99$  & 0.130588 & 1779.06 & --- & $+$\\
1 & $1/2$ & $2$     & 0.130519 & --- & --- & ---\\
20 & $0.95$ & $191/95$ & 0.0117110 & 2.00117 & 27.1425 & $+$\\
20 & $0.99$ & $199/99$ & 0.00239054 & 0.163188 & 67.0272 & $-$\\
20 & $0.9999$ & $191/95$ & 0.0000240202 & 0.00143025 & 72.7865 & $-$\\
\bottomrule
\end{tabular}
\caption{All exterior stationary points for $\ell=m$,
$w=m\sqrt{\lambda}/2$ and $u^2=Yw^2$. Each quoted
$x=(r-r_+)/r_+$ is the center of an open enclosure with half-width
$10^{-5}$ times the displayed value. The final column gives the sign
at the minimum.}
\label{tab:examples}
\end{table}

Table~\ref{tab:examples} uses the same angular bounds at the actual
subextremal parameter $s=\lambda(u^2-w^2)$. We enclose $K$ between
rationals separated by $3\times10^{-10}$, then recompute $P$ directly
from Eq.~\eqref{eq:numerator}. Every coefficient is affine in $K$.
Testing the two angular endpoints proves opposite polynomial signs
at the radial endpoints of each proposed bracket. For every row the
number of disjoint sign changes equals the Descartes upper bound from
the coefficient signs throughout the angular bracket. This certifies
the complete list of simple exterior roots. Bounding
$-\mathcal N$ on each rectangle in $(x,K)$ gives the sign of
$V_1-\omega^2$ there. Floating-point angular and radial solvers supply
candidate brackets only. The reproducibility script accepts a bracket
only after checking it with rational arithmetic.

In the first four rows the minimum moves to infinity as $Y$ increases
toward $2$. To see its limiting scale, set $v=1/x$ and rewrite
$P(x)/x^4=A+Bv+Cv^2+Dv^3+Ev^4$.
At $Y=2$ the chosen mode has $A=0$, $B>0$ and a simple root at
$v=0$. For $Y$ just below $2$, $v\sim-A/B>0$, hence
$x_{\rm min}\sim B/[(1+\lambda)w^2(2-Y)]$. A search only for
finite double roots would miss this change in count. In the fifth
and last rows $Y$ is fixed and the extrema remain in the same order,
but the minimum moves below the probe energy as the spin changes.

\subsection{Locating a synchronized mode by two-sided shooting}
\label{sec:shooting}

Theorem~\ref{thm:cloud} leaves the spin of an individual cloud undetermined.
For $\ell=m=20$ and $Y=21/10$ we locate a candidate numerically.
The extremal angular parameter is $t_0=110$.
The trial $S\propto\sin^{20}\theta$ gives
$K_{20,20}(110)\le 420-110+110/43$ and hence
$b_{20,20}(21/10)\le-140+220/43<-1/2$.
Existence for some subextremal spin is thus already guaranteed by the theorem.

To determine a spin, set $\kappa=w\sqrt{Y-1}$, $\eta=(Y-2)(1+\lambda)w^2$
and expand $F_\lambda$ in Eq.~\eqref{eq:syncF} at zero.
The constant and linear coefficients are
$g_0=-K-\eta$ and $g_1=-\kappa^2d-\eta+m^2\lambda/d$.
Inserting $R=1+A x+B x^2+O(x^3)$ into $(pR_x)_x+F_\lambda R=0$
gives $d A+g_0=0$ and $4dB+(2+g_0)A+g_1=0$.
We use the resulting quadratic and its derivative at $x=\epsilon$
to initialize the outward integration. From Eq.~\eqref{eq:tail} the
decaying branch has
\begin{equation}
 \frac{R_x}{R}=-\kappa-\frac{1+\eta/(2\kappa)}{x}+O(x^{-2}) .
\end{equation}
At $x=X$ we initialize the inward solution with $R=1$ and this
logarithmic derivative truncated at order $X^{-1}$.
At a common interior radius $x_m$ we normalize each vector
$(R,R_x)$ to unit Euclidean norm. Their determinant vanishes when the
two solutions are proportional. With exact endpoint solutions this
criterion imposes both boundary conditions.

We integrate with the explicit Runge--Kutta method DOP853 and find the
zero by Brent's method on $0.965\le\lambda\le0.977$.
For $(\epsilon,X,x_m)=(10^{-9},8,0.30)$ and relative tolerance
$10^{-11}$, the endpoint determinants of the spin bracket are
approximately $-0.211$ and $0.260$. The zero gives
\begin{equation}
 \lambda\simeq0.97382321056,\qquad w\simeq9.999120562,\qquad
 K\simeq315.2665323 .
\end{equation}
In five runs we vary $\epsilon$ from $10^{-5}$ to $10^{-9}$,
$X$ from 2 to 8, $x_m$ from 0.23 to 0.37 and the relative tolerance
from $10^{-7}$ to $10^{-12}$. Two runs use the radial coefficient
directly from $U/\Delta$ and a 32-state angular matrix in a spherical
harmonic basis. The other three use Eq.~\eqref{eq:syncF} and the
prolate characteristic value from SciPy. The largest difference between
the five spins is $1.8\times10^{-11}$.
No radial zero is detected on either integrated interval at any of the
matched roots. The data are consistent with a nodeless cloud.
The spread measures sensitivity to the tested choices. Rigorous bounds
on the spin and a certified node count would require control of the
endpoint truncations and integration errors. This calculation uses real
frequencies throughout.

\subsection{Following a sequence toward extremality}\label{sec:sequence}

For $\ell=m=10$ and $Y=9/4$, the angular calculation gives
$\gamma^2\simeq7.2060560$ and the predicted coefficient in
Eq.~\eqref{eq:accumulation} is $\pi/\gamma\simeq1.1703104$.
Table~\ref{tab:sequence} samples seven indices of the same family.
The offset in the last column changes slowly at large $j$, accounting
for the slow convergence of $L_j/j$. The analytic estimate bounds
the offset. A limit for the offset or the adjacent spacing would
require a sharper estimate.

\begin{table}[htbp]
\centering
\begin{tabular}{rrrr}
\toprule
$j$ & $L_j=-\log(1-\lambda_j)$ & $L_j/j$ & $L_j-j\pi/\gamma$\\
\midrule
1 & 5.616817 & 5.616817 & 4.446507\\
2 & 6.681641 & 3.340821 & 4.341020\\
5 & 10.116144 & 2.023229 & 4.264592\\
10 & 15.963226 & 1.596323 & 4.260122\\
20 & 27.666307 & 1.383315 & 4.260100\\
40 & 51.072515 & 1.276813 & 4.260100\\
80 & 97.884930 & 1.223562 & 4.260100\\
\bottomrule
\end{tabular}
\caption{Numerical crossings for $\ell=m=10$, $Y=9/4$ at synchronization.
The shooting parameter $L$ preserves the distinction between successive
spins even when binary64 cannot represent $1-e^{-L}$ distinctly from 1.
The radial equation retains $d=e^{-L}$ explicitly in the horizon factors.}
\label{tab:sequence}
\end{table}

To follow high radial indices, set $t=\log x$, $\rho=x/(x+d)$
and denote $t$ derivatives by dots. Substitution gives
$\ddot R+\rho\dot R+\rho F_\lambda R=0$. With $f=\sqrt{x+d}\,R$
the first derivative cancels. Using $\dot\rho=\rho(1-\rho)$ gives
$\ddot f+k f=0$, $k=\rho(F_\lambda-1/2)+\rho^2/4$.
Write $(f,\dot f/\gamma)=A(\sin\vartheta,\cos\vartheta)$ with a
continuous phase. Eliminating $\dot A$ gives
\begin{equation}
 \dot\vartheta=\gamma\cos^2\vartheta+(k/\gamma)\sin^2\vartheta.
\end{equation}
With $\kappa=\sqrt{Y-1}\,w$, we propagate the horizon phase
$\pi/2$ from $x=de^{-27}$ and the decaying phase
$\operatorname{atan2}(\gamma,-\kappa X)$ from $X=8$. These are
leading-order endpoint data. Vary $L$ until the phase difference
at $x=0.25$ equals $(j-1)\pi$, corresponding to $j-1$ interior zeros.
The equation is integrated with DOP853 using relative and absolute
tolerances $2\times10^{-12}$ and $2\times10^{-13}$, and the matching
equation is solved by Brent's method with absolute tolerance
$5\times10^{-10}$ in $L$.

A second integration uses $R,\dot R$, horizon cutoff $de^{-32}$,
outer cutoff $X=12$ and matching radius $0.35$. It tests the
Wronskian and counts radial zeros directly, with a 24-harmonic angular
matrix in place of the prolate characteristic value. It detects $j-1$
zeros for each entry and changes $L$ by at most $7.4\times10^{-10}$.
The agreement tests sensitivity to the formulation and cutoffs.
The values in this table have no certified error enclosures.

\section{Physical interpretation and limits}\label{sec:discussion}

The two thresholds measure different effects of the same near-horizon coefficient. For the
normal form in Boyer--Lindquist radius, $b=0$ marks the loss of a uniform single-maximum
result. One can read the signs of the radial polynomial without selecting a horizon solution.
For a cloud the radial gradient enters the energy integral. Its lower bound shifts the
transition to $b=-1/2$. At either equality the corresponding existence test still fails. In
particular a calculation that locates an allowed pocket at $\ell=m=5$, $Y=2.1$ and then infers
a cloud has missed a positive kinetic term. A regular decaying solution at this ratio for any
subextremal spin would falsify the cloud exclusion. The shooting determinant and the integral
in Eq.~\eqref{eq:form} provide independent diagnostics for such a candidate.

Changing radial representation can alter the extrema. In a new coordinate $s$ with $r=r(s)$,
$r'>0$, the substitution $\psi(r(s))=\sqrt{r'}\,f(s)$ cancels the first derivative. Two
differentiations give
\[
 f''+\big[(r')^2(\omega^2-V_1)+\tfrac12\{r,s\}\big]f=0,\qquad
 \{r,s\}=r'''/r'-\tfrac32(r''/r')^2 .
\]
The extra Schwarzian derivative depends on the map. The spectral test follows the same physical
solutions with their transformed boundary conditions. It therefore survives a regular
invertible change of representation. Local continuation from a cloud determines the sign of the
growth rate near one tuned mass. It leaves the full unstable spectrum at fixed black-hole
parameters open.

A scalar cloud is a test-field configuration. No-hair statements involve assumptions on the
matter model and its symmetries~\cite{r12,r13}. Coupled Einstein--Klein--Gordon solutions with
a complex scalar have been constructed numerically~\cite{r20}, and bifurcating families have
been established rigorously~\cite{r21}. Their existence and nonlinear stability require the
coupled equations. The original sufficient region and its dark-sector projection are retained
in Appendix~\ref{sec:dark}. In the low-frequency regime the two thresholds provide a more
specific diagnostic. They tell us when the potential obstructs trapping, when the radial
kinetic energy obstructs a cloud, and where the full boundary value problem admits a tuned
solution.

\appendix
\section{The earlier sufficient region in dark-sector variables}\label{sec:dark}

The region in the earlier working paper can be recovered directly from the exterior polynomial. Take
\begin{equation}\label{eq:old}
 \mu<\sqrt2\,m\Omega_H,\qquad q^2\le (1-\lambda^2)/2,\qquad q=\omega/\mu>0 .
\end{equation}
Multiplying the inequalities gives $\omega<m\Omega_H\sqrt{1-\lambda^2}<m\Omega_H$. Also
$Y\ge2/(1-\lambda^2)>2$. Thus $A>0$ and the bracket in \eqref{eq:b-pure} obeys
\[
 (3-\lambda^2)Y-6\lambda\ge 2\frac{3-\lambda^2}{1-\lambda^2}-6\lambda
 =6(1-\lambda)+\frac{4\lambda^2}{1-\lambda^2}>0 .
\]
The bound for $B$ used here follows from the angular inequality and $w\le m/2$ independently of
the value of $Y$. This proves the earlier single-maximum claim, including equality in the
frequency bound. Its spin dependence is sufficient. It leaves out parts of the single-maximum
region, as is already apparent for $m=1$.

Write $\chi=a/M$, $\alpha=M\mu$, $\beta=\sqrt{1-\chi^2}$. Then $r_\pm=M(1\pm\beta)$,
$\lambda=(1-\beta)/(1+\beta)$, $M\Omega_H=\sqrt\lambda/2$ and $\chi=2\sqrt\lambda/(1+\lambda)$.
Substitution into \eqref{eq:old} gives
\begin{equation}
 0<\alpha/m<\sqrt{\lambda/2},\qquad 0<q\le\frac{\sqrt{2\beta}}{1+\beta}.
\end{equation}
At fixed $s=\alpha/m>0$ and $q>0$, the first condition requires $\lambda>2s^2$ and the second
requires $\lambda^2\le1-2q^2$. The spin interval exists precisely if $2q^2+4s^4<1$, because
$2s^2<\sqrt{1-2q^2}$ with both sides nonnegative. The derivative
$d\chi/d\lambda=(1-\lambda)/[\sqrt\lambda(1+\lambda)^2]>0$ gives
\begin{equation}
 \frac{2\sqrt2\,s}{1+2s^2}<\chi\le
 \frac{2(1-2q^2)^{1/4}}{1+\sqrt{1-2q^2}} .
\end{equation}
This projection describes only \eqref{eq:old}. In the slow-rotation limit
$\lambda\sim\chi^2/4$, the mass ceiling tends to zero. At fast rotation the frequency ceiling
in \eqref{eq:old} tends to zero as $\sqrt{2\beta}$, whereas the uniform result $q\le1/\sqrt3$
remains finite. For the synchronized sequence the relation is $\alpha/m=\sqrt{\lambda Y}/2$, so
specifying a particular particle mass and black-hole mass fixes the required $\lambda$.
Existence for some $\lambda$ supplies no guarantee at that prescribed pair of masses.

Restoring units gives $\alpha=G M_{\rm phys} m_b/(\hbar c_{\rm light})$ for boson rest mass
$m_b$ and black-hole mass $M_{\rm phys}$. Conversion to a particle energy is $m_b c_{\rm
light}^2=\alpha\hbar c_{\rm light}^3/(G M_{\rm phys})$. At weak coupling and fixed quantum
numbers the hydrogenic real frequency has
$\operatorname{Re}\omega/\mu=1-\alpha^2/(2N^2)+O(\alpha^4)$ with $N=n_r+\ell+1$ and
$n_r\ge0$~\cite{r6,gravatom}. It approaches unity as $\alpha\to0$. The two thresholds derived
for $Y\ge2$ concern a different frequency range. Observational exclusions would require growth
rates, system ages and a model for the black hole's spin history.

\section{Algebraic examples of wells above and below the trial energy}\label{sec:examples}
\label{sec:witnesses}
A minimum of $V_1$ can sit above the energy $\omega^2$ of the probe used to construct it. The
following two examples separate these questions with exact inequalities. Set $\ell=m=20$,
$w=10\sqrt{\lambda}$ and $u^2=2w^2+1$. Both examples have $w<u/\sqrt{2}$,
$w<m\sqrt{\lambda}/(1+\lambda)$ and $u^2<2m^2\lambda/(1+\lambda)^2$. The mass bounds are
$191<304000/1521$ and $199<7920000/39601$, respectively. The coefficient of the normal-form
equation has the sign of $\mathcal N$ in Eq.~\eqref{eq:numerator} outside the horizon. We call
an interval with $\mathcal N>0$ separated from the horizon by $\mathcal N<0$ and bounded on the
right by $\mathcal N<0$ an allowed pocket. This is a test at the given energy.

Apply the spherical trial bound in Eq.~\eqref{eq:trial} at the squared angular parameter $c^2$
of each trial. For $\lambda=19/20$, one has $w^2=95$, $u^2=191$ and $1644/5\le K\le71148/215$.
Direct expansion gives
\begin{align}
 P(x)={}&\tfrac{39}{20}x^4+(2K-\tfrac{287391}{400})x^3
       +(\tfrac{3}{20}K+\tfrac{22347}{400})x^2\nonumber\\
 &+(\tfrac{K}{400}-\tfrac{171}{8000})x-\tfrac{381}{16000},\\
 \mathcal N(x)={}&-96x^4-\tfrac{231}{20}x^3+(\tfrac{7179}{20}-K)x^2
         -(\tfrac K{20}+\tfrac{7449}{400})x+\tfrac{381}{1600}.
\end{align}
The values of $P$ at $x=0,1,3$ have signs $-,+,-$ throughout the angular bracket. For instance
$P(1)\ge 752589/16000$ and $P(3)\le-288456069/688000$ follow by substitution at the respective
bracket endpoints. Since $P(x)\to+\infty$ as $x\to+\infty$, there are three distinct exterior
stationary points. A fourth root lies between the horizons by the opposite horizon signs,
exhausting the degree. The minimum lies in $(1,3)$. Yet $\mathcal N'(x)\le
-\tfrac{693}{20}x^2+\tfrac{603}{10}x-\tfrac{561}{16}<0$ on $x>0$, by dropping $-384x^3$ and
using the lower bound for $K$. The quadratic has negative discriminant. There is just one
positive zero of $\mathcal N$, before $x=1$ since $\mathcal N(1)<0$. The local minimum exceeds
$\omega^2$.

For $\lambda=99/100$, one has $w^2=99$, $u^2=199$ and $321\le K\le13902/43$. Now the numerator is
\begin{equation}
 \mathcal N(x)=-100x^4-\tfrac{399}{100}x^3+(\tfrac{39003}{100}-K)x^2
     -(\tfrac K{100}+\tfrac{39601}{10000})x+\tfrac{397}{40000}.
\end{equation}
At $x=0,1/20,1/2,1$ its signs are $+,-,+,-$. To check the middle two evaluations, $\mathcal
N(1/20)\le-141703/800000$ and $\mathcal N(1/2)\ge2183207/344000$ follow from the lower and
upper angular bounds, respectively. There are three exterior turning points and an allowed
pocket between the last two. A fourth root of $\mathcal N$ is negative since $\mathcal
N(x)\to-\infty$ as $x\to-\infty$ and $\mathcal N(0)>0$. The stationary-point signs are again
$-,+,-,+$ for $P$ at $0,1/20,1/2,+\infty$. Thus the two profiles have the same number of
extrema while the numbers of turning points at their respective probe energies differ. All
signs follow from rational arithmetic without using a computed spheroidal eigenvalue.

\section*{Declaration of AI assistance}
AI tools assisted with formula checking, independent recalculation, and language polishing. 

\end{document}